\documentclass[a4paper,fleqn]{cas-dc}

\usepackage[authoryear]{natbib}
\usepackage{booktabs}
\usepackage{bm}
\makeatletter\let\primitiveinput\@@input\makeatother

\newtheorem{theorem}{Theorem}

\newtheorem{proposition}[theorem]{Proposition}
\newtheorem{remark}{Remark}
\newproof{proof}{Proof}

\newcommand{\solver}{PRS}

\begin{document}
\let\WriteBookmarks\relax
\def\floatpagepagefraction{1}
\def\textpagefraction{.001}
\emergencystretch=2em

\shorttitle{Closing the $30\times250$ OR-Library MKP instances}
\shortauthors{S. Boussier, M. Vasquez and E. SanJuan}

\title [mode = title]{Closing the OR-Library instances of the 0--1 Multidimensional Knapsack Problem with 30 constraints and 250 variables by parallel resolution search}

\author[1]{Sylvain Boussier}[orcid=0009-0008-8074-7492]
\cormark[1]
\ead{sylvain.boussier@univ-avignon.fr}
\credit{Conceptualization, Methodology, Software, Validation, Formal analysis, Investigation, Resources, Data curation, Writing -- original draft, Writing -- review \& editing, Visualization, Project administration}

\affiliation[1]{organization={LIA, Avignon Universit\'e},
            addressline={339 chemin des Meinajaries, BP 1228},
            city={84911 Avignon Cedex 9},
            country={France}}

\author[2]{Michel Vasquez}
\ead{mcl.vasquez@free.fr}
\credit{Conceptualization, Validation, Formal analysis}

\author[1]{Eric SanJuan}
\ead{eric.sanjuan@univ-avignon.fr}
\credit{Validation, Formal analysis, Resources}

\affiliation[2]{organization={Independent researcher},
            country={France}}

\cortext[1]{Corresponding author}

\begin{abstract}
The OR-Library contains thirty instances of the 0--1 Multidimensional Knapsack
Problem with $30$ constraints and $250$ variables. Seven of them were solved in
2010; the other twenty-three had been open since 1998. We prove all thirty
optimal, twenty-three of them for the first time. A proof takes from four
minutes to $34$ hours of $64$-core servers and a few hundred megabytes of
memory; twenty-eight proofs ran on one server, and the two longest were
divided between two. Our solver, \solver{} (parallel resolution search),
runs many copies of the resolution search of Chv\'atal (1997) in parallel.
Its main ingredient,
which we call \emph{split-and-keep-half}, lets a busy
worker give away half of its region and keep every clause it has learned.
The core oracle was also brought in line with current branch-and-bound
practice, which is where most of the speed-up over our earlier solver comes
from. Every optimal value equals the best value heuristics had already found
without being able to prove it. On the same machines a state-of-the-art
mixed-integer programming solver is slower on the proofs it completes, needs orders of magnitude more
memory, and fails on seven instances. An ablation study measures what each
ingredient contributes. In particular, on six 100-variable instances,
resolution search does not make a proof
shorter when the optimal solution is given, but it makes the solver several
times faster than branch and bound alone when the optimal solution has to be
found on the way. The optimal solutions are publicly available.
\end{abstract}

\begin{highlights}
\item The 23 open instances with 30 constraints and 250 variables are proved optimal
\item Split-and-keep-half: a worker cedes half of its region and keeps its learned clauses
\item The improved core oracle divides the running time by 8.5 in the ablation
\item Proofs take 4 minutes to 34 hours; a state-of-the-art solver completes 23 of 30
\item Every optimum equals the best value that published heuristics had reached
\end{highlights}


\maketitle

\section{Introduction}\label{sec:intro}
In the 0--1 Multidimensional Knapsack Problem (MKP) we choose a subset of $n$
items of maximum profit under $m$ capacity constraints. The problem is
strongly NP-hard. It models capital budgeting, cutting and resource-allocation
decisions, and several surveys cover it
\citep{freville2004overview,puchinger2010structure,cacchiani2022knapsackII}.
It is a popular test problem for metaheuristics
\citep[e.g.][]{lai2018two,gupta2022diversified,li2024adaptive,xu2024finding}.
Exact methods are fewer. The main ones are the implicit enumeration of
\citet{vimont2008reduced}, the multi-level search of
\citet{boussier2010multilevel}, the core-based algorithm of
\citet{mansini2012coral} and the constraint reduction of
\citet{setzer2020empirical}.

Most experiments use the $270$ instances of \citet{chu1998genetic}, available
in the OR-Library \citep{beasley1990orlibrary}. There are thirty instances for
each $n\in\{100,250,500\}$ and each $m\in\{5,10,30\}$. All instances with
$m\le10$ or $n=100$ are now solved. The last two classes to be closed were
$10\times500$ \citep{boussier2010multilevel} and $30\times100$
\citep{mansini2012coral}.

The sixty instances with $m=30$ and $n\ge250$ are harder. For $n=250$, the
2010 method solved seven of the thirty instances, all among the ten with the
loosest capacities. The other twenty-three have stayed open since.
\citet{mansini2012coral} give the best values they reached in five hours and
say that the class is not solved. The corrected tables of
\citet{setzer2020corrigendum} mark the values that are proved optimal, and
they mark those seven only. Later papers still call the class open
\citep{dokka2022revisiting,xu2024finding}. Heuristics, on the other hand, have
been run on the instances with thirty constraints many times
\citep[e.g.][]{vasquez2001hybrid,vasquez2005improved}, and \citet{lai2018two} and
\citet{setzer2020corrigendum} list the best values they found. We do not
consider the $30\times500$ instances here.

In this paper we solve all twenty-three open instances, and the seven others
again. We do it with a
parallel version of resolution search \citep{chvatal1997resolution}, which we
call \solver{} (parallel resolution search). As far as
we know, resolution search has not been parallelized before. Parallel branch
and bound, in contrast, has a long history \citep{gendron1994parallel}. In the
terms of that survey, our solver is an asynchronous single-pool scheme. Its
units of work are not tree nodes but whole regions, each explored from start
to end by one worker. A run handles one to two thousand such regions, so the
pool is never a bottleneck. For the MKP, the only parallel exact algorithm we
know of is the best-first branch and bound of
\citet{plateau1989supercomputer}, run on a four-processor Cray~2; other
parallel work on this problem concerns heuristics
\citep[e.g.][]{fingler2014cuda}.

Our contributions are the following.
\begin{enumerate}
\item A parallel exact solver (Section~\ref{sec:parallel}). It starts from the
hyperplane decomposition of \citet{vasquez2001hybrid}, as used in the exact
method of \citet{boussier2010multilevel}, splits each
hyperplane on the fractional variables of its linear programming (LP)
optimum, and balances the load with a scheme we
call \emph{split-and-keep-half}: a worker gives away half of its region and
keeps all the clauses it has learned. In resolution search this costs one
clause addition. For the same reason, the complete state of a run fits in a
checkpoint of a few tens of kilobytes.
\item A change to the sequential engine (Section~\ref{sec:engine}): the oracle
now bounds the nodes whose free variables are all basic instead of
enumerating them.
\item Optimality proofs for the twenty-three open instances
(Section~\ref{sec:experiments}). Every optimal value equals the best value
reported in the literature. The heuristics had found the optimum on every
instance; only the proof was missing.
\item A comparison with a state-of-the-art mixed-integer programming (MIP)
solver on the same hardware.
When that solver completes its proof, ours is $1.4$ to $49$ times faster. On
seven instances it does not complete it. In six of them the cause is its list
of open nodes, which becomes too large for the memory and has to go to disk.
Our search state never exceeds $n$ clauses per worker.
\item An ablation study (Section~\ref{sec:ablation}). It measures what each
ingredient contributes. In particular it shows, on $30\times100$ instances,
what we gain by combining
resolution search with branch and bound: nothing when the optimal solution is
known in advance, and a factor of five when it has to be found during the
search.
\end{enumerate}

\section{Background: the sequential method}\label{sec:background}
Our solver builds on the exact method of \citet{boussier2010multilevel}, which
we summarize here. The MKP is
\begin{equation}\label{eq:mkp}
\begin{alignedat}{2}
  \max\quad        & \textstyle\sum_{j\in N} c_j x_j \\
  \text{s.t.}\quad & \textstyle\sum_{j\in N} a_{ij} x_j \le b_i, \qquad && i\in M,\\
                   & x_j \in \{0,1\}, && j\in N,
\end{alignedat}
\end{equation}
with $N=\{1,\dots,n\}$, $M=\{1,\dots,m\}$ and non-negative integer data. We
write $\mathrm{LB}$ for the value of the best solution found so far, the
\emph{incumbent}.

\subsection{Hyperplane decomposition}\label{sec:hyper}
If we add the constraint $\mathbf{e}^\top x = k$ to (\ref{eq:mkp}), we obtain a
subproblem that we call the hyperplane $H_k$. Its LP bound $\mathrm{ub}_k$ is
tighter than the bound of the plain relaxation. Each feasible solution belongs
to exactly one hyperplane, so we can solve the MKP by solving one hyperplane
after the other. Only the values of $k$ with $\mathrm{ub}_k>\mathrm{LB}$ need
to be searched. On our instances there are four to six of them. This
decomposition was introduced by \citet{vasquez2001hybrid}, who ran a local
search inside each of these hyperplanes; \citet{boussier2010multilevel} used
it in an exact method.
\begin{remark}[First structural property]\label{rem:indep}
The hyperplanes are independent subproblems. They are linked only through the
incumbent: $H_k$ can be dropped as soon as $\mathrm{LB}+1 > \mathrm{ub}_k$.
\end{remark}

\subsection{Resolution search}\label{sec:rs}
\citet{chvatal1997resolution} proposed resolution search as an alternative to
implicit enumeration for 0--1 programs. Its main advantage is that a poor
branching order hurts it much less. It is related to dynamic backtracking
\citep{ginsberg1993dynamic}. \citet{hanafi2002resolution} studied its links
with branch and bound, and \citet{posta2011generalized} generalized it.

We only need a few notions. A \emph{clause} is a partial assignment of the
variables. A clause \emph{covers} a vector $x\in\{0,1\}^n$ if $x$ agrees with
it on every variable it fixes. Resolution search keeps a family $\mathcal{F}$
of clauses. Each clause certifies that the vectors it covers cannot improve
the incumbent. From $\mathcal{F}$ the method derives a partial assignment
$u_{\mathcal F}$ such that no completion of $u_{\mathcal F}$ is covered by a
clause of the family. A procedure called $\mathrm{obstacle}$ then starts from
$u_{\mathcal F}$. It returns either a better solution or a new clause $S$,
called an \emph{obstacle}, which is added to the family. When two clauses
disagree on exactly one variable, they are merged by \emph{resolution}. This
keeps the family \emph{path-like}, and a path-like family has at most $n$
clauses. The search ends when it derives the empty clause, which covers every
vector.

\subsection{How a hyperplane is searched}\label{sec:levels}
Inside a hyperplane, the search relies on the reduced costs of the LP optimum.
If we set a non-basic variable to the value it does not have in the LP
optimum, the bound decreases by at least its reduced cost. So a partial
assignment whose total cost exceeds the gap $\mathrm{ub}_k-\mathrm{LB}$ cannot
lead to a better solution. In the same way, a variable whose reduced cost
alone exceeds the remaining gap can be fixed at its LP value.

A call of $\mathrm{obstacle}$ has two phases. In the first phase it extends
$u_{\mathcal F}$: it takes the variables in decreasing order of reduced cost
and sets each one to its rounded LP value, until the bound or a constraint
fails. In the second phase it frees the last variables it has set, so that the
free variables form a \emph{core} of limited size. An \emph{oracle} then
explores the core completely. The variables that stay fixed form the obstacle
$S$. The oracle has two levels of its own. The first is a branch and bound in
the style of \citet{vimont2008reduced}: it solves an LP at each node and
branches on the non-basic variables in decreasing order of reduced cost. The
second is a plain depth-first enumeration, used when few variables remain
free.

To summarize, resolution search handles the top of the search tree, where a
wrong decision is costly and its robustness to the branching order is useful.
The bottom of the tree goes to an enumeration that is cheap per node.

\section{Parallel resolution search}\label{sec:parallel}

\subsection{Workers and jobs}\label{sec:procmodel}
We parallelize along the hyperplane decomposition. A \emph{job} is a region of
a hyperplane $H_k$. A \emph{worker} explores one job with the complete
sequential search of Section~\ref{sec:background} and its own family of
clauses. Workers are POSIX processes created with \texttt{fork()}. They share
one small memory area that contains $\mathrm{LB}$, the incumbent, a few
counters and a mailbox (Section~\ref{sec:keephalf}). We use no thread library
and no message passing.

When a worker finds a better solution, it updates $\mathrm{LB}$ with a
compare-and-swap loop and then copies its solution. The two steps together
are not atomic: if two workers improve $\mathrm{LB}$ almost at the same time,
the stored vector can be that of the smaller of the two values. This cannot
affect a proof, because the workers read only $\mathrm{LB}$, and the vector
we publish is checked against the instance data
(Section~\ref{sec:setting}). Each worker reads
$\mathrm{LB}$ again before every call of $\mathrm{obstacle}$, and it stops as
soon as $\mathrm{LB}+1 > \mathrm{ub}_k$ for its job. The incumbent is the only
information that workers share.

A parent process keeps at most $P$ workers running, where $P$ is the number of
hardware threads. It starts the jobs hyperplane by hyperplane, in decreasing
order of $\mathrm{ub}_k$. The most promising regions therefore start first,
and a good incumbent found early reduces the work everywhere
\citep{pruul1988branch,gendron1994parallel}.

\subsection{Splitting the hyperplanes}\label{sec:split}
With $P=64$ and four to six hyperplanes, most processors would be idle. We
therefore split each hyperplane into $2^d$ jobs. To do so we take the $d$ most
fractional variables of its LP optimum and fix them in all $2^d$ possible
ways. We choose the smallest $d$ that gives at least $2P$ jobs, with a cap
of $d=4$. With $P=64$ the cap applies, and a run starts with $64$ to $96$
jobs. This is
one way to create the initial work of a parallel branch and bound
\citep{gendron1994parallel}. The most fractional variables are basic and have
a zero reduced cost. Both halves of a split therefore keep the bound of the
hyperplane, and we can expect them to be of similar difficulty. If a split
variable happens to be non-basic, we tighten the bound of the half that
contradicts its LP value by its reduced cost.

\subsection{Split-and-keep-half}\label{sec:keephalf}
Static splitting is not enough. Jobs differ a lot in difficulty, and near the
end of a run a few long jobs keep a few workers busy while the other
processors have nothing to do. We therefore let running workers give away
part of their job.

\begin{figure}
\footnotesize
\hrule\smallskip
\begin{verbatim}
worker(job):
  F := empty family
  repeat
    if LB + 1 > ub(job): stop
    if open jobs < P and T0 has elapsed:
      x_j := next split variable
      v := value of x_j in u_F, or 1 if free
      publish the half {x_j = v} of the job
      add the unit clause {x_j = v} to F
      if F derives the empty clause: stop
    (value, S) := obstacle(u_F, LB)
    if value > LB: publish value and solution
    add S to F
    if F derives the empty clause: stop
\end{verbatim}
\smallskip\hrule
\caption{Main loop of a worker. $T_0$ is counted from the start of the job or
from its last cession.}\label{fig:worker}
\end{figure}

Figure~\ref{fig:worker} shows the main loop of a worker. A worker cedes work
when fewer jobs are open than there are workers, and at most once every
$T_0=5$\,s. It takes the next split variable $x_j$ of its hyperplane and
publishes the half $\{x_j=v\}$ of its job in the mailbox, in a slot that it
claims with a compare-and-swap. The parent turns this half into a new job,
which a new worker explores from scratch. The first worker continues with the
other half, $\{x_j=1-v\}$.

The important point is that this worker does \emph{not} restart. It adds the
unit clause $\{x_j=v\}$ to its family, with the normal clause-addition step of
resolution search. The clause records that somebody else takes care of this
half. All the other clauses stay in the family, so the worker keeps everything
it has learned.

Two details complete the scheme. First, if $u_{\mathcal F}$ already fixes
$x_j$, then $v$ must be that value; otherwise the clause could not be added to
the family. If $x_j$ is free, we take $v=1$. Second, a job is split at most
$12$ times in total, including the static splits, so that jobs stay large.

\subsection{Why resolution search makes this easy}\label{sec:whyrs}
Load balancing is standard in parallel branch and bound. An idle processor
takes unexplored nodes from the stack of a busy one
\citep{gendron1994parallel}. Distributed versions of this idea have closed
open MIPLIB instances on tens of thousands of cores
\citep{shinano2016paraSCIP}. The scheme closest to ours is that of
\citet{rao1987parallel}, where an idle processor receives half of the stack
of a busy one above a given depth.

In all these schemes, a processor gives away tree nodes that it has not
explored yet. What a branch and bound cannot do is split the subtree it is
exploring \emph{now}. Its knowledge (bounds and fixations) is attached
to positions in the tree. If it leaves its position, it loses what it has
deduced below it.
\begin{remark}[Second structural property]\label{rem:state}
In resolution search, the complete state of the exploration is the family
$\mathcal{F}$ of learned clauses. Restricting the search to the half
$\{x_j=1-v\}$ is the same as adding the unit clause $\{x_j=v\}$ to
$\mathcal{F}$. Giving away work is therefore a native operation of the method.
\end{remark}
This has three consequences. First, we need no special machinery: the unit
clause goes through the usual resolution step. Second, nothing is lost in the
split, because a clause is valid on the whole region of the job and not at
one position of a tree. Third, the state is \emph{bounded}. A path-like family
has at most $n$ clauses of $2n$ bits, that is $16$\,kB per worker for $n=250$.

The third point deserves a comment. The family describes what has been
\emph{refuted}. A branch and bound must store what remains to be
\emph{explored}. With depth-first search this is a stack of size $O(n)$, but
then nothing is learned. With best-bound search, as in MIP solvers, it is a
list of open nodes that can grow exponentially. Section~\ref{sec:gurobi}
shows the practical effect.

\paragraph{Example.}
We use the notation of \citet{chvatal1997resolution}. A clause is a string of
literals: $x_j$ means $x_j=0$ and $\bar{x}_j$ means $x_j=1$. Each clause $C_i$
has a \emph{witness} literal $w_i\in C_i$. The assignment $u_{\mathcal F}$
contains the literals of all clauses except the witnesses, plus the
complements of the witnesses. Suppose a worker holds
\begin{align*}
C_1 &= \bar{x}_1 x_3 & (w_1 &= \bar{x}_1),\\
C_2 &= x_1 \bar{x}_4 & (w_2 &= \bar{x}_4),\\
C_3 &= x_1 x_4 \bar{x}_6 & (w_3 &= \bar{x}_6),
\end{align*}
so that $u_{\mathcal F}=(x_1{=}0,\,x_3{=}0,\,x_4{=}0,\,x_6{=}0)$.

If the split variable is $x_5$, which is free, the worker cedes $\{x_5=1\}$
and adds $S=\bar{x}_5$. The clause simply becomes $C_4$, and the search
continues in $\{x_5=0\}$.

If the split variable is $x_6$, which $u_{\mathcal F}$ fixes at $0$, the
worker must cede $\{x_6=0\}$ and add $S=x_6$. This clause contradicts the
witness of $C_3$, so the two are resolved; the result contradicts the witness
of $C_2$, and so on:
\begin{gather*}
S\nabla C_3 = x_1x_4,\qquad
(S\nabla C_3)\nabla C_2 = x_1,\\
\big((S\nabla C_3)\nabla C_2\big)\nabla C_1 = x_3 .
\end{gather*}
The clause $x_3$ replaces $C_1$, and $u_{\mathcal F}$ becomes
\[
(x_3{=}1,\,x_1{=}0,\,x_4{=}0,\,x_6{=}0).
\]
The worker has treated the cession
exactly as if it had refuted the half $\{x_6=0\}$ itself. If the last
resolvent had been empty, the whole job would be done and the worker would
stop.

In this second case the new $u_{\mathcal F}$ still contains $x_6=0$. So the
worker is not confined to the half it kept, and the two workers may explore
some common ground. This is harmless: together they cover the job, which is
all we need. It is the price of a protocol that costs one clause addition and
a few bytes in the mailbox.

\subsection{Correctness}\label{sec:correctness}
\begin{proposition}\label{prop:correct}
The parallel scheme returns the optimal value, whatever the number of workers
and the order in which the processes run.
\end{proposition}
\begin{proof}
Each feasible solution belongs to exactly one hyperplane, and static splitting
divides each hyperplane into disjoint jobs. Every feasible solution therefore
belongs to exactly one initial job. Call a point \emph{non-improving} when its
value does not exceed $\mathrm{LB}$. Since $\mathrm{LB}$ never decreases, a
non-improving point remains so. We show that every point of every job is
non-improving when the run ends.

\emph{Invariant.} Call a clause of a worker \emph{valid} if every point of
the job that it covers is either non-improving or in a half that the worker
has ceded. All the clauses of the family are valid, because a clause enters
the family in one of three ways. An obstacle returned by the oracle covers
only non-improving points. The unit clause added at a cession covers exactly
the ceded half. A resolvent covers only points that one of its two parents
covers~\citep{chvatal1997resolution}, so it is valid when both parents are.

\emph{End of a worker.} A worker stops in two cases only. In the first,
$\mathrm{LB}+1>\mathrm{ub}_k$, and every point of its job is non-improving.
In the second, it derives the empty clause. This clause covers the whole job
and it is valid, so every point of the job is non-improving or ceded.

\emph{Ceded halves.} Each ceded half is a new job, explored by a new worker
to which the same argument applies. A job is split a bounded number of times,
so the cessions form a finite tree. By induction on this tree, from the jobs
that cede nothing up to the initial jobs, every point of every initial job is
non-improving.

\emph{Incumbent.} The only quantity that the workers share is $\mathrm{LB}$.
It is updated by atomic operations and it only increases, so no improving
solution is lost. At the end no feasible solution has a value above
$\mathrm{LB}$, which is therefore the optimal value. The argument uses
neither $P$ nor the order in which the processes run: they change only the
running time.
\end{proof}

\subsection{Checkpointing}\label{sec:checkpoint}
Remark~\ref{rem:state} has a second practical consequence: a run can be saved
and resumed. The state of a worker is its family and the description of its
job (a hyperplane and its split fixations); everything else, including
$u_{\mathcal F}$, can be recomputed from the family and the instance data. A snapshot of all the
workers takes a few tens of kilobytes, so every checkpoint is a complete
snapshot, with no journal and nothing to replay. Conflict-driven satisfiability (SAT) solvers
restart in the same way: they keep the learned clauses and drop the rest.

On a signal, the parent stops starting jobs and sets a flag in the shared
memory. Each worker stops at its next clause addition, where its family is
consistent, writes the family to a file with a checksum, and exits. The parent
then writes a manifest with the incumbent, the split variables and the open
jobs, and commits everything with an atomic directory rename. Because an
oracle call can take minutes, the oracle also checks the flag; an interrupted
call is dropped and its clause is not added, but the better solutions it found
are kept. A restart rebuilds the job queue from the manifest. Since the number
of workers does not appear in the saved state, a run can resume with a
different number of workers or on another machine. For the same reason a
checkpoint can be split. Its open jobs are dealt out to several checkpoints,
which are restored on different machines; the proof is complete when every
part has finished. We used this for the two longest proofs of
Section~\ref{sec:experiments}.

Errors are harmless in one direction only. If a worker fails to write its
file, the checkpoint is abandoned and the previous one remains valid: only
time is lost. Three errors could damage a proof: a job dropped from the
manifest, a corrupted clause, and an incumbent lower than the one under which
the clauses were learned. A checkpoint is therefore committed only if every
interrupted worker has written its file and no worker has failed. Each file
carries a checksum, and the incumbent is part of the manifest.

We tested the scheme on eight instances of the $10\times100$, $30\times100$
and $10\times250$ classes: we forced checkpoints every $2$ to $60$\,s, killed
runs and restarted them from the previous checkpoint, and resumed a run of $4$
workers with $15$ and then $8$. The optimal value was always that of the
uninterrupted run, the number of oracle calls stayed in the usual range, and a
file with one modified byte was rejected. In an earlier campaign with a slower
version of the solver, the proof of instance~$1$ was spread over $58$
successive runs and $347$\,h.

\section{Changes to the sequential engine}\label{sec:engine}

\subsection{Core size and enumeration threshold}\label{sec:tuning}
We changed two settings of the 2010 method. First, the core size was variable:
it grew from $20$ to $60$ variables and went back to $20$ at each improvement
of $\mathrm{LB}$. We now use a fixed core of $60$ variables.
Section~\ref{sec:ablation} shows what this choice gains and loses. Second, the
oracle switched from branch and bound to enumeration at $20$ free variables.
It now switches at $3$. The reason is that the enumeration first builds bound
tables, in $O(mn^2)$ operations. For a node with fifteen free variables, these
tables cost as much as seven LPs of the kind described in
Section~\ref{sec:oracle}, and these LPs usually refute the node before any
table is needed.

\subsection{The core oracle}\label{sec:oracle}
The oracle of the 2010 method has a weakness that appears only with many
constraints. Its branch and bound branches on the non-basic variables of the
LP optimum. When all the free variables of a node are basic, there is nothing
to branch on, and the node went to the enumeration whatever its size. With $5$
or $10$ constraints such a node has at most $m+1$ free variables, and this is
harmless. With $30$ constraints it can have $31$, which is far too many for a
blind enumeration. In profiles of long runs, a worker spent $61$ to $76\%$ of
its time in these enumerations. We now branch such a node on its most
fractional variable and bound it with its LP, like any other node.

We also brought the LP code of the oracle in line with common practice. A node
no longer solves its LP from scratch. It re-optimizes the dictionary of its
parent with the dual simplex, and it stops as soon as the bound is good enough
to discard the node. Rounding errors accumulate over many pivots, and we do
not want a decision to depend on them. Every decision therefore uses a
\emph{safeguarded} bound. Let $z$ be the value of the dictionary and $d_j$
the reduced costs of its non-basic variables, which are all at zero in the
coordinates of the dictionary. By weak duality the optimum of the LP is at
most
\[
z+\sum_{j}\max(0,d_j)\,u_j ,
\]
where $u_j$ is the range of variable~$j$: $1$ for a 0--1 variable, and the
capacity of its row for a slack. In exact arithmetic the sum is zero at a
dual-feasible dictionary. Here it accounts for the reduced costs that the
tolerances of the simplex and the rounding errors have left positive. A
decision that falls within $10^{-3}$ of its threshold is not taken on a
re-optimized dictionary: the node is solved again from scratch. A dictionary
is also rebuilt from scratch after $400$ pivots. This is a safeguard and not
a certificate. Like the 2010 code and like MIP solvers, the oracle works in
floating-point arithmetic, and the entries of a dictionary carry rounding
errors themselves. A bound computed from the original data and the dual
multipliers with directed rounding \citep{neumaier2004safe} would be
rigorous; we leave it for future work.

Section~\ref{sec:abl-oracle} measures the effect of these changes.

\section{Computational results}\label{sec:experiments}
We consider the thirty $30\times250$ instances of the OR-Library, numbered $0$
to $29$. The capacity of each constraint is $0.25$ times the sum of its
weights for instances $0$--$9$, $0.5$ times for $10$--$19$ and $0.75$ times
for $20$--$29$. \citet{boussier2010multilevel} solved instances $20$--$24$,
$26$ and $27$. We ran these seven again. The twenty-three others were open,
and they are the main subject of this section.

\subsection{Setting}\label{sec:setting}
All runs use the same type of server: one AMD EPYC 7763 ($64$ cores at
$2.45$\,GHz, simultaneous multithreading disabled) with $64$ or $256$\,GB of
memory, under Ubuntu 24.04. Each server runs one instance at a time. Our
solver is compiled
with g++~13.3.0 (\texttt{-O3 -march=native}) and uses $64$ workers. It starts from the greedy solution of
the 2010 method and receives no other information. It stops when optimality is
proved; there is no gap tolerance.

A long run is a chain of six-hour segments: the solver stops at a checkpoint
and restarts from it (Section~\ref{sec:checkpoint}), and its clock runs on.
Instances $6$ and $8$ are the only ones that did not stay on one server. We
split their checkpoints after $13.7$ and $10.7$\,h and continued on two
servers, each with $64$ workers and half of the open jobs; later we split one
of the two halves again. The two servers did not communicate. This cost
nothing here: the optimal value was already known at the first split, so
neither server could have improved the bound of the other. For these two instances
Table~\ref{tbl:closed} gives the sum of the times of all the servers. The
proofs were complete $25.6$ and $23.1$\,h after the start, not counting the
pauses of the splits.

We compare it with Gurobi~13.0.3 on the same servers, with $64$ threads. We
set the relative and absolute gap tolerances to zero, so that Gurobi also
stops on a proof of optimality, and we give it no initial solution. Its
feasibility and integrality tolerances keep their default values. Gurobi
has the whole server: its $64$ threads, its memory and its disk. By default
it keeps the open nodes in main memory, and a first run on instance~$25$
filled the memory of the server in $1.7$\,h; the runs reported here let it
write open nodes to disk once they occupy $20$\,GB, or $30$\,GB in the first
runs (parameter \texttt{NodefileStart}). Most runs also limit the memory that
Gurobi allocates (parameter \texttt{MemLimit}, $35$ to $56$\,GB). The earlier runs had a time limit, of seven days in most
cases; only the run on instance~$14$ reached it. The later runs had none. With
that one exception, a run ends when it proves optimality, when it fails, or
when the memory or the disk of the server is full.

Our solver is asynchronous, so its running time varies from one run to the
next; the variation is at most $5\%$ in the experiment of
Section~\ref{sec:abl-par}. Gurobi is deterministic for a given seed, but its
running time depends on the seed. Each time we report comes from a single
run.

\paragraph{Checks.}
The solver is written in C++ and starts from the code of the 2010 method. We did not
want the results to rest on this code alone, and the checks we made are of
different strengths. Each optimal solution is checked against the instance
data by a separate program of thirty lines, published with the solutions:
objective value and all thirty constraints. This shows that the value is
attained, not that it is optimal. Sixteen of the twenty-three new
optimal values are confirmed by the proofs of Gurobi, an independent solver
(Section~\ref{sec:gurobi}). Five of the seven others, instances $4$, $7$,
$13$, $14$ and~$19$, had also been proved in separate runs by an earlier
version of our solver, whose oracle solved every LP from scratch. This is a
weaker confirmation, because the two versions share the method and most of
the code. Instances $6$ and~$8$ have one proof each. The new oracle was compared with the earlier
one by hashing the answer of every call: the answers are identical. The
ablation study of Section~\ref{sec:ablation} was run on a cloud machine with
one worker.

\subsection{Results}\label{sec:results}
\begin{table}
\centering
\caption{The thirty $30\times250$ instances: optimal value and running times
in hours, with 64 workers or threads on the same hardware. Instances
$20$--$24$, $26$ and $27$ were proved optimal in 2010 and are proved again
here; the other twenty-three were open.}
\label{tbl:closed}
\small
\begin{tabular}{@{}lrrrrr@{}}
\toprule
 & & \multicolumn{2}{c}{\solver} & \multicolumn{2}{c}{Gurobi}\\
\cmidrule(lr){3-4}\cmidrule(lr){5-6}
Pb & Optimum & $t_{\mathrm{opt}}$ & $t_{\mathrm{tot}}$ & $t_{\mathrm{opt}}$ & $t_{\mathrm{tot}}$\\
\midrule
0  & 56842 & 0.2 & \textbf{0.5} & 11.6 & 13.1 \\
1  & 58520 & 7.2 & \textbf{7.3} & $<0.1$ & 10.2 \\
2  & 56614 & 0.2 & \textbf{0.7} & 0.1 & 13.4 \\
3  & 56930 & $<0.1$ & \textbf{1.3} & $<0.1$ & 23.1 \\
4  & 56629 & $<0.1$ & \textbf{3.2} & $<0.1$ & $>142.2^{\dagger}$ \\
5  & 57205 & 0.1 & \textbf{2.0} & 0.1 & 98.0 \\
6  & 56357 & 0.5 & \textbf{34.1} & $<0.1$ & $>142^{\dagger}$ \\
7  & 56457 & $<0.1$ & \textbf{0.9} & $<0.1$ & $>31.9^{\dagger}$ \\
8  & 57474 & 6.8 & \textbf{31.9} & $<0.1$ & $>123.2^{\dagger}$ \\
9  & 56447 & $<0.1$ & \textbf{1.5} & $<0.1$ & 31.6 \\
10 & 107770 & 1.0 & \textbf{1.6} & 0.1 & 28.0 \\
11 & 108392 & 0.1 & \textbf{1.5} & 3.5 & 54.8 \\
12 & 106442 & $<0.1$ & \textbf{1.5} & $<0.1$ & 40.7 \\
13 & 106876 & 0.1 & \textbf{7.5} & 30.6 & $>139.5^{\ddagger}$ \\
14 & 107414 & $<0.1$ & \textbf{3.8} & $<0.1$ & $>168.0^{\S}$ \\
15 & 107271 & $<0.1$ & \textbf{3.3} & $<0.1$ & 99.0 \\
16 & 106372 & 0.1 & \textbf{1.4} & $<0.1$ & 26.7 \\
17 & 104032 & 0.1 & \textbf{2.5} & $<0.1$ & 103.6 \\
18 & 106856 & $<0.1$ & \textbf{1.8} & $<0.1$ & 41.8 \\
19 & 105780 & $<0.1$ & \textbf{9.4} & $<0.1$ & $>151.7^{\ddagger}$ \\
20 & 150163 & 0.1 & \textbf{0.1} & $<0.1$ & 0.6 \\
21 & 149958 & 0.1 & \textbf{0.3} & $<0.1$ & 0.5 \\
22 & 153007 & 0.1 & \textbf{0.2} & $<0.1$ & 0.8 \\
23 & 153234 & $<0.1$ & \textbf{0.1} & $<0.1$ & 0.7 \\
24 & 150287 & $<0.1$ & \textbf{0.1} & $<0.1$ & 0.5 \\
25 & 148574 & 0.1 & \textbf{0.3} & $<0.1$ & 2.5 \\
26 & 147477 & $<0.1$ & \textbf{0.1} & $<0.1$ & 0.7 \\
27 & 152912 & $<0.1$ & \textbf{0.1} & $<0.1$ & 1.3 \\
28 & 149570 & $<0.1$ & \textbf{0.3} & $<0.1$ & 2.2 \\
29 & 149668 & 0.2 & \textbf{0.4} & $<0.1$ & 1.7 \\
\bottomrule
\end{tabular}
\normalsize

\smallskip
\footnotesize{$t_{\mathrm{opt}}$: time when the optimal solution is found;
$t_{\mathrm{tot}}$: total time of the run, that is, of the optimality proof;
$<0.1$: less than three minutes. The better $t_{\mathrm{tot}}$ of each row is
in bold. A time preceded by $>$ belongs to a run that
stopped before the end of its proof: $^{\dagger}$~memory or disk full;
$^{\ddagger}$~input/output error on a node file; $^{\S}$~seven-day limit.}
\end{table}

Table~\ref{tbl:closed} gives the optimal value of each instance and the
running times of both solvers. All thirty instances are solved.

Every optimal value equals the best value reported in the literature
\citep{lai2018two,setzer2020corrigendum}. The heuristics had already found the
optimum on every instance: there was nothing left to find in this class, only
something left to prove. Four of these values are better than those of our 2010
paper. The values of instances $1$, $6$ and~$10$ already appear in the tables
of \citet{mansini2012coral}, and \citet{lai2018two} found the value of
instance~$8$.

The proofs of the twenty-three open instances take between $0.3$ and
$34.1$\,h, with a median of $1.6$\,h. Twenty-one of them take less than ten
hours, and $53$\,h in total. The times of instances $6$ and~$8$ are sums over
two servers (Section~\ref{sec:setting}). The seven instances of 2010 take $4$
to $16$ minutes.

The method has no primal heuristic: it finds its solutions as a by-product of
the proof. Yet the optimal solution is found within a quarter of an hour on
nineteen of the twenty-three open instances. It is late on instances $1$
and~$8$, and on instance~$1$ it arrives at the very end of the run.

\subsection{Comparison with Gurobi}\label{sec:gurobi}
\paragraph{Speed.}
Gurobi completes twenty-three of the thirty proofs: the seven of 2010 and
sixteen of the twenty-three open instances. Our solver is faster on each of
them. The ratio of the running times is $2$ to $10$ on the seven instances of
2010. On the sixteen others it goes from $1.4$ on instance~$1$ to $49$ on
instance~$5$, with a median of $20$. It grows with the length of the proof:
it is between $4$ and $8$ on the three instances that Gurobi solves in about
two hours, and between $30$ and $50$ on the three that take it about a
hundred hours.

For finding solutions, neither solver dominates, although Gurobi has
dedicated heuristics and ours has none. On most instances both have the
optimal solution within a quarter of an hour, which matters little for proofs
that take hours. The real differences concern six instances: Gurobi needs
hours on instances $0$, $11$ and~$13$, and our solver needs one hour on
instance~$10$ and about seven hours on instances $1$ and~$8$.

\paragraph{Proofs that Gurobi does not complete.}
Gurobi stops before the end of its proof on seven instances. Six of these
stops are linked to the size of its list of open nodes. The memory of the
server is exhausted on instances $4$ and~$7$. The node files fill the
$228$\,GB disk on instances $6$ and~$8$, with $917$ and $794$~million open
nodes. On instances $13$ and~$19$ the solver fails while reading or writing a
node file, although the disk is far from full. The seventh stop, on
instance~$14$, is the seven-day limit. When these runs stop, the remaining gap
is between $0.08$ and $0.40\%$.

Were these proofs close to the end? In the sixteen completed proofs of open
instances, the number of open nodes reaches its peak between $20$ and $77\%$
of the running time and then falls to zero. On instances $6$, $8$, $13$
and~$19$ it was still growing when the run ended. On instances $7$ and~$14$
it had passed its peak and had fallen by about a third, from $140$ to
$87$~million nodes and from $444$ to $305$~million. These two proofs may have
been close to their end, and we count them as undecided.

We do not claim that the solver is at fault. We only observe that no Gurobi
proof longer than $103.6$\,h completed, and that the largest list of open
nodes in a completed proof had $284$~million nodes, against more than
$700$~million in each of the four runs that ended on a full disk or on a
node-file error.

\paragraph{Memory.}
This situation cannot occur with resolution search, because its state is the
family of clauses (Section~\ref{sec:whyrs}). On the seven short proofs of
Section~\ref{sec:abl-par}, the parent and the $64$ workers together use at
most $46$\,MB. In runs of $147$ to $363$\,h with an earlier version of the
solver, the workers never used more than $60$\,MB, and the LP dictionaries of
the present oracle add at most $1$\,MB per worker. We therefore count about
$0.1$\,GB for a long run. Gurobi uses $41$ to $60$\,GB of resident memory,
plus up to $228$\,GB of node files. This also affects its parallel
efficiency: on average over a run, it keeps only $11$ to $36$ of the $64$
cores busy.

\paragraph{SCIP.}
We also ran SCIP~$10$, whose conflict analysis \citep{achterberg2007conflict}
is the technique closest to resolution search, on the seven instances of
Section~\ref{sec:abl-par}. With $64$ threads in concurrent mode and a limit of
one hour, it finds the optimal value of each instance but proves none: the
remaining gap is about $0.16\%$. Our solver proves these
instances in $4$ to $16$ minutes. The concurrent mode of SCIP runs independent
searches and is not a parallel branch and bound, so this is only an
indication.

\section{Ablation study}\label{sec:ablation}
What does each ingredient contribute? To find out, we removed them one at a
time. We could not do this on the $30\times250$ instances, where a weakened
solver might not finish. We used six $30\times100$ instances of the
OR-Library instead: instances $0$, $1$ and $3$ (capacity ratio $0.25$), $11$
($0.5$), $20$ and $21$ ($0.75$). We ran every variant with a single worker.
The search is then deterministic, and CPU time measures the amount of work.

We also ran every variant twice on each instance. The first run starts from
the greedy solution, as in Section~\ref{sec:experiments}; we call it a
\emph{cold start}. The second run receives the optimal solution as its
initial incumbent. It has nothing to find and only has to prove optimality.
Comparing the two runs tells us whether an ingredient helps the proof or the
search for the optimum.

The reference is the solver of Section~\ref{sec:experiments}. It solves the six
instances in $0.7$ to $41$\,s when the optimum is supplied and in $11$ to
$72$\,s from a cold start. Table~\ref{tbl:ablation} gives the CPU time of each
variant divided by that of the reference. All runs end with the correct
optimal value. The main findings are the following.
\begin{enumerate}
\item Resolution search does not shorten a proof when the optimum is
supplied. But it makes the solver five times less sensitive to the quality of
the incumbent than branch and bound alone.
\item The core size mainly affects the search for solutions: a large core
proves faster, a small core finds the optimum sooner.
\item The changes to the oracle give a factor of $8.5$ together. They work in
combination, not one by one.
\end{enumerate}

\begin{table*}
\centering
\caption{Ablation on six $30\times100$ instances with one worker: CPU time
divided by that of the reference (geometric mean and range over the
instances), and cost of a cold start for each configuration.}
\label{tbl:ablation}
\small
\begin{tabular}{@{}lrrrrr@{}}
\toprule
 & \multicolumn{2}{c}{optimum supplied} & \multicolumn{2}{c}{cold start} & cold/proof\\
\cmidrule(lr){2-3}\cmidrule(lr){4-5}
Configuration & mean & range & mean & range & \\
\midrule
Reference & 1 & & 1 & & 7.9 \\
\midrule
Branch and bound alone, no resolution search & 0.97 & 0.89--1.11 & 5.02 & 2.15--13.1 & 41 \\
\midrule
Warm start and LP branching, enumeration threshold 15 & 2.38 & 2.13--2.93 & 2.84 & 2.60--2.96 & 9.4 \\
Warm start only, enumeration threshold 15 & 4.43 & 3.49--6.66 & 3.63 & 3.01--4.36 & 6.4 \\
LP branching only, enumeration threshold 15 & 7.68 & 6.90--8.52 & 7.08 & 5.77--9.47 & 7.3 \\
Original oracle, enumeration threshold 15 & 8.45 & 6.85--11.1 & 7.00 & 5.61--9.72 & 6.5 \\
Original oracle, enumeration threshold 20 & 9.27 & 7.29--11.9 & 8.14 & 5.71--11.4 & 6.9 \\
\midrule
Core of 50 variables & 1.07 & 1.00--1.15 & 0.50 & 0.29--0.84 & 3.7 \\
Core of 40 variables & 1.39 & 1.28--1.51 & 0.41 & 0.32--0.85 & 2.3 \\
Core of 30 variables & 2.95 & 2.14--3.65 & 0.85 & 0.57--2.04 & 2.3 \\
Core of 20 variables & 9.20 & 6.12--12.7 & 2.72 & 1.34--7.06 & 2.3 \\
Adaptive core (20 to 60), one variable per 20 calls & 1.00 & 0.92--1.14 & 0.30 & 0.22--0.63 & 2.3 \\
\bottomrule
\end{tabular}
\normalsize

\smallskip
\footnotesize{Reference: the solver of Section~\ref{sec:experiments}
(resolution search, oracle of Section~\ref{sec:oracle}, enumeration threshold
$3$, core of $60$ variables). Cold/proof: time from a cold start
divided by the time of the same configuration when the optimum is supplied
(geometric mean).}
\end{table*}

\subsection{Resolution search}\label{sec:abl-rs}
In the second row of Table~\ref{tbl:ablation} we remove resolution search.
Each hyperplane goes directly to the branch and bound of the oracle, which we
extended to handle all $100$ variables. When the optimum is supplied, the two
solvers take the same time, within $11\%$ on every instance. So resolution
search does not make the proof itself shorter.

The difference appears from a cold start. There the solver without resolution
search is five times slower on average, and thirteen times slower on
instance~$3$. The last column shows the same effect in another way. Not
knowing the optimum costs a factor of $41$ to branch and bound alone ($13$ to
$233$ depending on the instance), and a factor of $7.9$ to the combined
method ($1.6$ to $42$). This is the property that
\citet{chvatal1997resolution} expected from resolution search: it suffers
less from what the search does not know yet. Here we measure it with the same
bounds and the same code on both sides.

This also answers a natural objection: would a good heuristic followed by a
branch and bound not do as well? It would if the heuristic returned the
optimum. If it does not, branch and bound alone can lose a factor of five, as
the cold start shows. The combined method loses nothing in the first case and
is protected in the second.

We must add two limits. First, with $100$ variables and a core of $60$,
resolution search controls at most $40$ variables, and the branch and bound
does most of the work in both solvers. We did not run branch and bound alone
on $250$ variables, so we cannot say that the two would still be equal there.
Second, we tested only two starting points: the greedy solution and the
optimum.

The dependence on the incumbent also exists at $250$ variables. On instance~$1$
of the $30\times250$ class, with an earlier and slower version of the solver,
the proof took $347.2$\,h from a cold start and $29.9$\,h when the optimum was
supplied, a factor of $11.6$. With the present version, the optimum of this
instance is still found only at the very end of the run
(Table~\ref{tbl:closed}).

\subsection{Core oracle}\label{sec:abl-oracle}
The next five rows put back the oracle of the 2010 method, change by change:
first the enumeration threshold, then each of the two changes to the code,
then both.
\emph{Warm start} means that a node re-optimizes the dictionary of its parent.
\emph{LP branching} is the new treatment of nodes whose free variables are all
basic. The \emph{original oracle} is that of the 2010 method and has neither.
All these variants make exactly the same oracle calls as the reference; only
the cost of a call changes.

The original oracle is $8.5$ times slower when the optimum is supplied and
$7.0$ times slower from a cold start. Warm start alone gives a factor of
$1.9$. LP branching alone gives almost nothing ($1.10$), because bounding an
all-basic node does not pay as long as each LP is solved from scratch.
Together they give $3.5$, more than the product of the two. Lowering the
enumeration threshold from $15$ to $3$ then gives another $2.4$. So the warm
start matters less by itself than because it makes the two other changes
worthwhile. The earlier change of the threshold from $20$ to $15$ is worth
$10\%$.

\subsection{Core size}\label{sec:abl-core}
The last rows change the size of the core, and here the two kinds of run give
opposite answers. For a proof, a larger core is better: $50$ variables cost
$7\%$ more than $60$, $40$ variables cost $39\%$ more, and $30$ variables cost
three times as much. From a cold start, a core of $40$ is $2.4$ times
\emph{faster} than a core of $60$. The reason is that it finds the optimum
much earlier: after $2$ to $23$\,s instead of $11$ to $72$\,s. The core size
is therefore mainly a setting for finding solutions.

The solver uses a fixed core of $60$. For this study we also put back the
adaptive core of the 2010 method: start with $20$ variables, grow to $60$, and
go back to $20$ at each improvement. With one variable added every $20$ oracle
calls (last row of the table), it proves as fast as the fixed core and is
$3.3$ times faster from a cold start. We tried it once on instance~$10$ of the
$30\times250$ class: $5279$\,s against $5854$\,s, and one run does not allow a
conclusion. We therefore kept the fixed core for the runs of
Table~\ref{tbl:closed}.

\subsection{Parallel ingredients}\label{sec:abl-par}
The parallel ingredients need several workers. We measured them with $64$
workers on the seven instances $20$--$24$, $26$ and~$27$, whose proofs take
from $4$ to $16$ minutes. We compare the solver with two variants: static
splitting only (no worker ever cedes work), and a variant in which a ceding
worker drops its family and restarts on the half it keeps. Each variant was
run twice on each instance (one run is missing), and two runs of the same
variant differ by at most $5\%$.

With static splitting only, the proofs take $1.7$ times longer in geometric
mean (from $0.95$ to $2.8$ over the instances): $8$ to $24$ of the $64$ cores
are busy on average, against $31$ to $60$ with split-and-keep-half. The gain
is in wall-clock time and not in work, since split-and-keep-half uses about
twice the CPU time. When the ceding worker drops its family, the proofs take
$1.2$ times longer (from $1.03$ to $1.49$). Both ingredients therefore
contribute: ceding work during the search, and keeping the clauses when
ceding. These instances are among the easiest of the class, and we did not
measure the hard ones.

\section{Discussion and perspectives}\label{sec:discussion}
\paragraph{Finding solutions.}
Resolution search has no primal phase. The procedure $\mathrm{obstacle}$ is
designed to refute regions, and it finds solutions only when the oracle meets
one. On this class this is not the handicap one might expect.
Section~\ref{sec:gurobi} shows that our solver finds the optimal solutions
about as early as a MIP solver with dedicated heuristics, and that each of the
two is late on a few instances. A MIP heuristic is therefore not what the
method lacks.

What remains is the cost of a late optimum when it happens.
Section~\ref{sec:ablation} measures it: a factor of $7.9$ between a cold start
and a pure proof on $30\times100$ instances, and $11.6$ on instance~$1$ of the
$30\times250$ class with an earlier version of the solver. With the present
version the optimum of that instance still arrives at the very end of the run.
Reducing this cost means making the search itself find good solutions earlier.
Two places to look are the branching order in $\mathrm{obstacle}$ and the
choice of the witness of a clause. We leave this for future work.

\paragraph{The end of a proof.}
Split-and-keep-half removes most of the idle time left by static splitting.
But a job can only be split a limited number of times, and the end of a run
depends on a few jobs. In a run of $81$\,h with an earlier version of the
solver, the proof of instance~$4$ spent its last six hours on fewer than $64$
open jobs and its last $1.6$\,h on a single one. The experiment of
Section~\ref{sec:abl-par} shows the same effect on short proofs: on two of
its seven instances, half of the cores are idle on average. Reducing this
idle time is the first thing to improve in the parallel scheme.

\paragraph{Several servers.}
The proofs of instances $6$ and~$8$ were finished on two servers
(Section~\ref{sec:setting}). We did this by hand: we divided the open jobs of
a checkpoint between the servers, which then ran without communication. It
shows that the jobs of a proof are independent and can be run on several
machines. It is not yet a distributed solver. For that, the servers must
exchange the value of the incumbent, and a server that runs out of work must
receive jobs from another one. We leave this for future work.

\paragraph{Sharing clauses.}
Parallel SAT solvers share learned clauses between threads
\citep{hamadi2009manysat}. Could our workers do the same? Not between the two
halves of a split. A clause learned in one half is valid only under the
fixation of that half. If we add this fixation to make the clause valid
everywhere, it no longer covers any point of the other half. Sharing could be
useful only between jobs whose fixations are not complementary, for example
between hyperplanes. We leave this question open, and this is why our workers
share only the incumbent.

\paragraph{Other problems.}
The cession mechanism does not depend on the MKP. It uses only the clause
addition and the resolution of \citet{chvatal1997resolution}. Only the bounds
(the hyperplanes and the reduced-cost fixing) are specific to the
problem. The same parallel scheme should therefore apply to other 0--1
programs solved by resolution search or by its generalization
\citep{posta2011generalized}. This remains to be tested. For the MKP itself,
the next step is the $30\times500$ class.

\section{Data disclosure}\label{sec:disclosure}
The optimal solutions of the thirty instances are
available in the GitHub repository
\url{https://github.com/boussier/mkp-optimal-solutions}, as one 0--1 vector
per instance, with the instance data and the checking program. The repository
also gives an optimal solution of every other instance of
\citet{chu1998genetic}, except the thirty $30\times500$ instances: $240$
instances in all. Anyone can check in $O(mn)$ operations that
a vector is feasible and has the stated value. The source code is not
released.

\section*{Funding}
This work was funded by the Laboratoire Informatique d'Avignon (LIA),
Avignon Universit\'e.

\section*{Declaration of generative AI and AI-assisted technologies in the manuscript preparation process}
The authors used Claude (Anthropic) to write parts of the code and to help draft and revise the text. The
authors reviewed and edited all content and take full responsibility for it.

\bibliographystyle{apalike-ejor}
\bibliography{cas-refs}

\end{document}